\documentclass[journal,10pt,]{IEEEtran}
\usepackage[english]{babel}				
\makeatletter
\adddialect\l@ENGLISH\l@english
\makeatother
\usepackage[T1]{fontenc}
\usepackage{pifont}
\usepackage{mathtools}
\usepackage{amsmath, amssymb, amsthm}
\usepackage{bm}
\usepackage[inline]{enumitem}

\usepackage{float}
\usepackage{stfloats}
\usepackage[section]{placeins}
\usepackage{balance}
\usepackage[nocompress]{cite}
\usepackage{xcolor}

\usepackage{lipsum}
\usepackage{graphicx}
\ifCLASSOPTIONcompsoc
    \usepackage[caption=false, font=normalsize, labelfont=sf, textfont=sf]{subfig}
\else
\usepackage[caption=false, font=footnotesize]{subfig}
\fi

\newtheoremstyle{colon}%
{}
{}
{\rm}%bodyfont
{}%indent
{\itshape}%headfont
{:}%head punctuation
{ }%space after head
{\thmname{#1}\thmnumber{ \itshape#2}\thmnote{ (#3)}}

\theoremstyle{colon}

\newcommand{\dddag}{%
  \mathbin{\vbox{\offinterlineskip\ialign{%
    \hfil##\hfil\cr
    \small{$\dagger$}\cr
    \noalign{\kern-0.5ex}
    \small{$\ddagger$}\cr
}}}}

\begin{document}
% Reduce spacing above and below equations

%\title{A Rate-Splitting-Based Architecture for Multi-Antenna CF Systems}
\title{Out-of-Cluster Interference Mitigation for Clustered Rate-Splitting-Based Cell-Free Multiple-Antenna Networks}

\author{
\IEEEauthorblockN{Andre R. Flores\IEEEauthorrefmark{1} and Rodrigo C. de Lamare\IEEEauthorrefmark{2}\IEEEauthorrefmark{3}}

\IEEEauthorblockA{\IEEEauthorrefmark{1}Polytechnic School,
University of São Paulo, São Paulo 05508-220, Brazil}

\IEEEauthorblockA{\IEEEauthorrefmark{2}Department of Electrical Engineering,
Pontifical Catholic University of Rio de Janeiro, Rio de Janeiro 22541-041, Brazil}

\IEEEauthorblockA{\IEEEauthorrefmark{3} School of Physics, Engineering and Technology,
University of York, York, U.K.}

\IEEEauthorblockA{Emails: andre.flores@usp.br, delamare@puc-rio.br, \vspace{-1.5em}}

}

% make the title area
\maketitle

% As a general rule, do not put math, special symbols or citations
% in the abstract
\begin{abstract}
In this work, we propose robust precoding techniques to mitigate the  out-of-cluster (OCL) interference in rate-splitting-based cell-free (CF) multiple-antenna systems. The  precoder design incorporates statistical knowledge of the OCL interference, thereby enhancing interference management as compared to conventional approaches. In particular, the proposed robust precoder employs the minimum mean-square error (MMSE) design criterion, incorporating a penalty function to take into account OCL interference. Closed-form expressions to obtain the sum-rate of CF systems employing the proposed precoder are derived. Simulation results show that the proposed precoder successfully suppresses both intra-cluster (ICL) and OCL interference.
\end{abstract}

% no keywords

% Reduce spacing above and below equations
%\setlength{\abovedisplayskip}{3pt}
%\setlength{\belowdisplayskip}{3pt}

% For peer review papers, you can put extra information on the cover
% page as needed:
% \ifCLASSOPTIONpeerreview
% \begin{center} \bfseries EDICS Category: 3-BBND \end{center}
% \fi
%
% For peerreview papers, this IEEEtran command inserts a page break and
% creates the second title. It will be ignored for other modes.
%\IEEEpeerreviewmaketitle

%\vspace{-1.25em}

\section{Introduction}
Current wireless communication networks are built around centralized base stations (BSs) that are strategically deployed to cover a given geographical area and simultaneously serve multiple users. While this architecture has supported previous generations of wireless services, it struggles to accommodate the stringent performance requirements imposed by emerging applications. These new services demand substantially higher data rates, improved reliability, enhanced quality-of-service, and ultra-low latency when compared to earlier standards \cite{Harsh2021}. A straightforward approach to meeting these requirements is to increase the density of BS deployments; however, this solution significantly aggravates multi-user interference (MUI), making interference management increasingly challenging \cite{Tse2005}.

Motivated by these challenges, a promising solution relies on cell-free (CF) multiple-input multiple-output (MIMO) systems as an effective framework for supporting next-generation wireless communications \cite{Elhoushy2021}. In contrast to traditional cellular architectures, CF MIMO replaces centralized BSs with a large number of geographically distributed access points (APs) interconnected through a central processing unit (CPU). These APs collaboratively serve users over the coverage area without predefined cell boundaries. Prior studies have demonstrated that CF MIMO systems can deliver superior energy efficiency and per-user throughput as compared to conventional BS-based deployments \cite{Ngo2017,Nguyen2017,mmimo,wence}, which has led to increased research interest in CF architectures.

Despite their performance advantages, CF MIMO systems face several practical challenges, including high signaling overhead, increased computational complexity, imperfect channel state information (CSI), and residual interference. In the downlink, these systems rely on precoding strategies to enable the simultaneous transmission of multiple users over shared time–frequency resources, with linear precoders—such as conjugate beamforming (CB) \cite{Nayebi2017}, zero-forcing (ZF) \cite{Nguyen2017}, and minimum mean-square error (MMSE) schemes \cite{Palhares2021,radmmsecf,rmmsecf}—being particularly attractive due to their favorable complexity–performance tradeoff. However, the large number of distributed APs inherent to CF architectures causes channel estimation and signaling to be increasingly demanding, making network-wide transmission strategies impractical for real-world deployments \cite{Bjoernson2020a}. To address these limitations, clustered CF MIMO architectures have been proposed, where subsets of APs jointly serve subsets of users, significantly reducing both the number of required channel estimates and the associated signaling while avoiding fully network-wide operation with either uplink or downlink scenarios \cite{Buzzi2017,Buzzi2020,rscf,srclust,rsa,iddllr,c&didd,iddocl}.

Although clustered CF architectures alleviate scalability and signaling constraints, they inherently introduce additional interference components. In particular, besides the intra-cluster (ICL) interference, users are also affected by out-of-cluster (OCL) interference, which can significantly deteriorate system performance and limit the full benefits of CF deployments. Interference originating outside the serving domain has been investigated in related wireless settings. For example, co-channel interference suppression in MIMO systems was addressed in \cite{Saddek2007} through the design of leakage-based precoders, while interference mitigation in clustered and multicell MIMO networks was studied in \cite{Zhang2009,Zhang2010,Choi2007}. The impact of interference induced by dense small-cell deployments in massive MIMO systems was analyzed in \cite{Ye2016}. More recently, strategies for handling out-of-system interference in distributed MIMO networks have been proposed in \cite{Shaik2024}, and an iterative soft cancellation scheme targeting both ICL and OCL interference in the uplink of clustered CF-MIMO systems was introduced in \cite{Ssettumba2025}. Nevertheless, the downlink of CF-MIMO systems poses a distinct interference scenario, characterized by unique challenges related to distributed transmission and imperfect CSI. This highlights the need for dedicated downlink-oriented techniques capable of jointly mitigating CSI imperfections as well as ICL and OCL interference in CF-MIMO systems.

This work develops a cluster-based CF MIMO framework for the downlink that jointly leverages robust minimum mean-square error (RMMSE) precoding and rate-splitting (RS) transmission to cope with imperfect CSIT, as well as ICL and OCL interference. Unlike existing RS-based CF approaches such as \cite{Flores2022,rscf} and \cite{Mishra2022} that employ successive interference cancellation \cite{mfsic,mbdf,spa,bfidd}, the proposed RS-CF scheme partitions users into multiple disjoint clusters, each served through a dedicated common message, while targeting OCL interference mitigation through precoding. The clusters are formed according to a user-centric strategy based on large-scale fading coefficients, enabling a scalable architecture. Within each cluster, a common stream is transmitted with a specific power allocation, allowing the RS mechanism to effectively absorb CSIT imperfections locally. In this way, the conventional CF structure benefits from RS transmission by enhancing robustness against channel uncertainty while mitigating both ICL and OCL interference. In particular, statistical information about the OCL interference is incorporated into the RMMSE precoder design to mitigate OCL interference. A sum-rate analysis is then conducted to quantify the performance, and numerical results validate the effectiveness of the proposed RS-based RMMSE framework under CF-MIMO deployment scenarios.

The rest of the paper is organized as follows. Section II presents the system model and the proposed cluster formation strategy. Section III introduces the RS-based robust MMSE precoding design, while the corresponding sum-rate analysis and the power allocation are detailed in Sections IV and V. Simulation results are reported and discussed in Section VI, and Section VII concludes the paper.

\section{System Model}
We consider a RS-based CF-MIMO architecture in which $M$ distributed access points (APs) jointly serve a total of $K$ users. Each user is equipped with a single antenna, whereas the $i$-th AP is equipped with $N_i$ antennas. To keep complexity low and reduce signaling among APs, the network is organized into $C$ non-overlapping clusters. Let $\mathcal{M}_i$ denote the set of APs assigned to cluster $i$, and let $\mathcal{K}_i$ represent the set of users associated with that cluster. It follows that the numbers o APs and the number of users in cluster $i$ is given by $\lvert\mathcal{M}_i\rvert=M_i$ and $\lvert\mathcal{K}_i\rvert=K_i$, respectively. The clustering structure satisfies $ \sum_{i=1}^{C} M_i = M,$ and $\sum_{i=1}^{C} K_i = K.$ Since data transmission occurs concurrently in all clusters over the same time-frequency resources, OCL interference inevitably occurs.

Let $\mathcal{M}^{(o)}_{i,m}$ denote the set containing the indices of the APs in cluster $m$ that generate interference when decoding the information intended for the users in cluster $i$. The cardinality of this set is denoted by $M^{(o)}_{i,m} = |\mathcal{M}^{(o)}_{i,m}|$, which satisfies $M^{(o)}_{i,m} \leq M_m.$ In the RS-CF architecture, the transmit signal of cluster $i$ is composed of one common stream and $K_i$ private streams. Thus, the transmitted vector is written as
\begin{equation}
\mathbf{x}_i=\mathbf{p}_{c,i}s_{c,i}+\sum_{k=1}^{K_i}\mathbf{p}_{k,i} s_{k,i},
\end{equation}
where $\mathbf{p}_{c,i} \in \mathbb{C}^{M_i}$ and $\mathbf{p}_{k,i} \in \mathbb{C}^{M_i}$ denote the precoding vectors for the common and private streams, respectively. The data symbols satisfy $\mathbb{E}[|s_{c,i}|^2] = 1$ and $\mathbb{E}[|s_{k,i}|^2] = 1$ and are mutually independent. The vector $\mathbf{x}_i$ is transmitted over a flat-fading channel represented by $\mathbf{G}_{i}^{H} \in \mathbb{C}^{K_i \times M_i}$. Any transmit vector from another cluster, say $\mathbf{x}_m$, produces OCL interference, as it reaches the users in cluster $i$ via the channel matrix $\mathbf{G}_{i,m}^{H} \in \mathbb{C}^{K_i \times M_m}$. Thus, $\mathbf{G}_{i,m}^{H}$ models the OCL interference channel from the APs in cluster $m$ to the users in cluster $i$. The received signal at the users in cluster $i$ is then given by
\begin{align}
\mathbf{y}_i
=&\mathbf{G}_{i}^{H}
\left(\mathbf{p}_{c,i} s_{c,i}+\sum_{k=1}^{K_i}\mathbf{p}_{k,i} s_{k,i}\right)\nonumber \\
&+\sum_{\substack{m=1 \\ m \neq i}}^{C}\mathbf{G}_{i,m}^{H}\left(\mathbf{p}_{c,m} s_{c,m}+\sum_{k=1}^{K_m}\mathbf{p}_{k,m} s_{k,m}\right)+\mathbf{n}_i,\label{received_signal_complete}
\end{align}
where $\mathbf{n}_i \sim \mathcal{CN}(\mathbf{0}, \sigma^2 \mathbf{I})$. To reduce the complexity of \eqref{received_signal_complete}, we introduce a binary selection matrix $\mathbf{U}_{i,m} \in \mathbb{C}^{M_m \times M^{(o)}_{i,m}}$ that extracts the APs in cluster $m$ generating interference at the users in cluster $i$. The effective OCL interference channel is defined as $\mathbf{G}^{(o)H}_{i,m}=\mathbf{G}_{i,m}^{H}\mathbf{U}_{i,m},$
where $\mathbf{G}^{(o)H}_{i,m} \in \mathbb{C}^{K_i \times M^{(o)}_{i,m}}$ contains only the most relevant interfering AP channels. The interfering signal is then
$ \mathbf{x}^{(o)}_{i,m} = \mathbf{U}_{i,m}^{T}\mathbf{x}_m \in \mathbb{C}^{M^{(o)}_{i,m}}$. The received signal at cluster $i$ becomes
\begin{equation}
\mathbf{y}_i^{(o)} = \mathbf{G}_{i}^{H}\mathbf{x}_i + \sum_{\substack{m=1 \\ m \neq i}}^{C}\mathbf{G}^{(o)H}_{i,m}
\mathbf{x}^{(o)}_{i,m}+\mathbf{n}_i.
\end{equation}
%\textcolor{red}{incluir expresão de $\mathbf{x}^{(o)}_{i,m}$}.

To obtain a compact representation of the entire network, we define the block-diagonal channel matrix $\mathbf{G}^{H}=\mathrm{diag}\left(
\mathbf{G}_{1}^{H},\mathbf{G}_{2}^{H},\ldots,\mathbf{G}_{C}^{H}
\right)\in \mathbb{C}^{K \times M}.$ Let $\bar{\mathbf{U}}_{i,m} \in \mathbb{C}^{M_m \times M_m}$ denote an expanded version of the selection matrix $\mathbf{U}_{i,m}$, obtained by inserting zero columns at the positions corresponding to the APs that are not selected. The effective OCL interference channel is then
$\bar{\mathbf{G}}_{i,m}^{(o)H}=\mathbf{G}_{i,m}^{H}\bar{\mathbf{U}}_{i,m}.$

Stacking all OCL interference blocks yields
\begin{equation}
\bar{\mathbf{G}}^{(o)H}
=
\begin{bmatrix}
\mathbf{0} & \bar{\mathbf{G}}^{(o)H}_{1,2} & \bar{\mathbf{G}}^{(o)H}_{1,3} & \cdots & \bar{\mathbf{G}}^{(o)H}_{1,C} \\
\bar{\mathbf{G}}^{(o)H}_{2,1} & \mathbf{0} & \bar{\mathbf{G}}^{(o)H}_{2,3} & \cdots & \bar{\mathbf{G}}^{(o)H}_{2,C} \\
\vdots & \vdots & \vdots & \ddots & \vdots \\
\bar{\mathbf{G}}^{(o)H}_{C,1} & \bar{\mathbf{G}}^{(o)H}_{C,2} & \bar{\mathbf{G}}^{(o)H}_{C,3} & \cdots & \mathbf{0}
\end{bmatrix}
\in \mathbb{C}^{K \times M}.
\end{equation}

The received signal of the entire RS-CF network is
\begin{equation}
\mathbf{y}=\mathbf{G}^{H}\mathbf{x}+\bar{\mathbf{G}}^{(o)H}\mathbf{x}+\mathbf{n},
\end{equation}
where
$\mathbf{x}=\left[\mathbf{x}_1^{H},\mathbf{x}_2^{H},\ldots,\mathbf{x}_C^{H}\right]^{H}\in\mathbb{C}^{M}$, and $\mathbf{n}=\left[\mathbf{n}_1^{H},\mathbf{n}_2^{H},\ldots,\mathbf{n}_C^{H}\right]^{H} \sim \mathcal{CN}(\mathbf{0},\sigma_n^2 \mathbf{I}_K)$.

The system is subject to a total transmit power constraint given by $\mathbb{E}\left[\|\mathbf{x}\|^{2}\right] = P_t,$ and operates under a time-division duplex (TDD) protocol. Channel state information (CSI) is therefore acquired by exploiting channel reciprocity. Let $\hat{g}_{m,k}$ denote the effective channel coefficient between the $m$-th AP and the $k$-th user. It is given by
\begin{equation}
\hat{g}_{m,k}=\sqrt{\zeta_{m,k}}\left(\sqrt{1+\sigma_e^2}\, h_{m,k}
-\sigma_e \tilde{h}_{m,k}\right),
\end{equation}
where $\zeta_{m,k}$ denotes the large-scale fading coefficient, $h_{m,k}$ represents the small-scale fading component, and $\tilde{h}_{m,k}$ accounts for the channel estimation error and has a complex Gaussian distribution with zero mean and unit variance, and the parameter $\sigma_e^2$ characterizes the quality of CSI through the variance of the channel estimation error. It follows that the channel coefficient between the $m$-th AP and the $k$-th user can be written as
\begin{equation}
g_{m,k}=\frac{1}{\tau}\left(\hat{g}_{m,k}+\tilde{g}_{m,k}\right),
\end{equation}
where
\begin{align}   
\tau&=\sqrt{1+\sigma_e^2}, & \tilde{g}_{m,k}&=\sigma_e^2\tilde{h}_{m,k}.
\end{align}
Thus, the overall channel matrices satisfy
\begin{equation}
\mathbf{G}^{H}=\frac{1}{\tau}\left(\hat{\mathbf{G}}^{H}+\tilde{\mathbf{G}}^{H}\right),
\end{equation}
\begin{equation}
\mathbf{G}^{(o)H}=\frac{1}{\tau}\left(\hat{\mathbf{G}}^{(o)H}+\tilde{\mathbf{G}}^{(o)H}\right).
\end{equation}

\section{Proposed RS-based RMMSE precoder}

Let us stack the common symbols in vector $\mathbf{s}_c=\left[s_{c,1},...,s_{c,2},\cdots,s_{c,C}\right]^{\text{T}}\in\mathbb{C}^K$
In the proposed RS-CF architecture, the transmitted signal is written as $\mathbf{x}=\mathbf{P}_{c}\mathbf{s}_{c}+\mathbf{P}_{p}\mathbf{s}_{p}$ $\mathbf{s}_{p}\in\mathbb{C}^{K}$ stacks the private symbols $s_{k,i}$, and $\mathbf{P}_{c}\in\mathbb{C}^{M\times K}$ and $\mathbf{P}_{p}\in\mathbb{C}^{M\times K}$ are the common and private precoding matrices, respectively. The received signal of the entire network is given by
\begin{equation}
\mathbf{y}=\mathbf{G}^{H}\mathbf{x}+\bar{\mathbf{G}}^{(o)H}\mathbf{x}+\mathbf{n}.
\end{equation}

\subsection{Proposed Robust Common Precoder Design}

The optimal linear common precoder aims to mitigate the OCL interference, which can be achieved by minimizing the power of $\boldsymbol{\Delta}_c=\frac{1}{\tau}\bar{\mathbf{G}}^{(o)^H}\mathbf{P}_c\mathbf{s}_c$, i.e., by enforcing $\mathbb{E}\!\left[\lVert\boldsymbol{\Delta}_c\rVert^2\right]\!\to\!0$. This precoder can be obtained by solving the optimization problem:
\vspace{-0.25em}
\begin{equation}
\begin{split}
    \left\{\mathbf{P}_c\right\}=& \arg\min 
    ~~\underbrace{\mathbb{E}\!\left[\lVert\mathbf{s}_c-f^{-1}\mathbf{y}\rVert^2\right]
    +\mathbb{E}\!\left[\lVert\boldsymbol{\Delta}_c\rVert^2\right]}_{J_c} \\
    &\text{subject to}~~
    \text{tr}\!\left(\mathbf{P}_c\mathbf{P}_c^H\right)
    =\alpha_c,
\end{split}
\label{minimization problem MMSE-RB}
\end{equation}
\vspace{-0.25em}
where $\text{tr}(\cdot)$ denotes the trace operator. Expanding the terms in $J_c$ yields
\begin{align}
    J_c&=K-\frac{1}{\tau}\text{tr}\!\left(\mathbf{P}_c^H\hat{\mathbf{G}}\right)
    -\frac{1}{\tau}\text{tr}\!\left(\hat{\mathbf{G}}^H\mathbf{P}_c\right)+\frac{1}{\tau^2}\text{tr}\!\left(\boldsymbol{\theta}\mathbf{P}_c\mathbf{P}_c^H\right) \nonumber\\
    &+\frac{}{\tau^2}\!\left[
    \text{tr}\!\left(\mathbf{P}_c\mathbf{P}_c^H\hat{\mathbf{G}}\hat{\mathbf{G}}^H\right)
    +\text{tr}\!\left(\mathbf{P}_c\mathbf{P}_c^H\boldsymbol{\theta}\right)
    \right]
    +\text{tr}\!\left(\mathbf{R}_n\right),
\end{align}
where $\boldsymbol{\theta}=\mathbb{E}\left[\bar{\mathbf{G}}^{(o)}\bar{\mathbf{G}}^{(o)^H}\right].$ The Lagrangian function associated with the optimization problem is given by
\begin{align}
    \mathcal{L}(\mathbf{P}_c,\lambda)
    &=K-\frac{1}{\tau}
    \left[
    \text{tr}\!\left(\mathbf{P}_c^H\hat{\mathbf{G}}\right)
    +\text{tr}\!\left(\hat{\mathbf{G}}^{H}\mathbf{P}_c\right)
    \right] \nonumber +\text{tr}\!\left(\mathbf{R}_n\right) \nonumber\\
    & \quad +{\tau^2}
    \left[ \text{tr}\!\left(\mathbf{P}_c\mathbf{P}_c^H\hat{\mathbf{G}}\hat{\mathbf{G}}^H\right)
    +\text{tr}\!\left(\mathbf{P}_c\mathbf{P}_c^H\boldsymbol{\theta}\right)
    \right] \nonumber\\
    & \quad+\frac{1}{\tau^2}\text{tr}\!\left(\boldsymbol{\theta}\mathbf{P}_c\mathbf{P}_c^{H}\right) \nonumber +\lambda\!\left[\text{tr}\!\left(\mathbf{P}_c\mathbf{P}_c^H\right)-\alpha_c\right].
\label{Lagrangian of the robust MMSE}
\end{align}

By computing the partial derivatives of the Lagrangian and setting them equal to zero, the following relations are obtained:
\vspace{-0.5em}
\begin{equation}
\mathbf{P}_c=\tau\bar{\mathbf{P}_c},
\end{equation}
\begin{equation}
\lambda=\frac{K\sigma_n^2}{\left(\alpha_c\right)}
-\frac{\textup{tr}\!\left(\mathbf{P}_p^{H}\boldsymbol{\theta}\mathbf{P}_c\right)}
{\tau^2\left(\alpha_c\right)},
\label{solution for lambda}
\end{equation}
\vspace{-0.5em}

where
\vspace{-0.5em}
\begin{equation}
\bar{\mathbf{P}}_c=
\big(
\underbrace{\hat{\mathbf{G}}\hat{\mathbf{G}}^H
+2\boldsymbol{\theta}
+\lambda\tau^2\mathbf{I}}_{\mathbf{P}_c^{(i)}}
\big)^{-1}\hat{\mathbf{G}},
\label{p_bar robust mmse}
\end{equation}
assuming that the inverse of $\mathbf{P}_c^{(i)}$ exists. It is worth noting that $\mathbf{P}_c$ depends on $\lambda$ and vice versa. To jointly determine these parameters, we adopt an alternating optimization procedure in which one variable is held fixed while the other is updated.

\subsection{Proposed Robust Private MMSE Precoder Design}

After decoding the common streams and applying successive interference cancellation, the received signal used for detecting the private streams is described by
\begin{equation}
\mathbf{y}_{p}=\mathbf{G}^{H}\mathbf{P}_{p}\mathbf{s}_{p}+\bar{\mathbf{G}}^{(o)H}\mathbf{P}_{p}\mathbf{s}_{p}+\mathbf{n}.
\end{equation}
Using the estimated channel, we have
\begin{equation}
\mathbf{y}'_{p}=\frac{1}{\tau}\hat{\mathbf{G}}^{H}\mathbf{P}_{p}\mathbf{s}_{p}+\mathbf{n}.
\end{equation}

The private robust MMSE precoder is obtained by minimizing the MSE between the transmitted symbols and the received signal with an OCL interference penalty:
\begin{align}
\{\mathbf{P}_{p},f\}=
\arg\min
\mathbb{E}&\left[\left\|\mathbf{s}_{p}-f^{-1}\mathbf{y}'_{p}\right\|^{2}\right]
+
\mathbb{E}\left[\left\|\frac{1}{\tau}\bar{\mathbf{G}}^{(o)H}\mathbf{P}_{p}\mathbf{s}_{p}\right\|^{2}\right]
\quad\\
&\text{s.t.}\quad
\mathrm{tr}(\mathbf{P}_{p}\mathbf{P}_{p}^{H})=P_t-\alpha_c,
\end{align}
where $f$ can be interpreted as an automatic gain control. The solution admits the structure
\begin{equation}
\mathbf{P}_{p}=f\tau\,
\end{equation}
\begin{equation}
    \bar{\mathbf{P}}_{p},\qquad
\bar{\mathbf{P}}_{p}=
\left(
\hat{\mathbf{G}}\hat{\mathbf{G}}^{H}
+f^{2}\boldsymbol{\Psi}
+f^{2}\tau^{2}\lambda\mathbf{I}
\right)^{-1}\hat{\mathbf{G}},
\end{equation}
where $\lambda$ enforces the total private power constraint and
\begin{equation}
f=\frac{1}{\tau}\sqrt{\frac{P_{t}-\alpha_c}{\mathrm{tr}(\bar{\mathbf{P}}_{p}\bar{\mathbf{P}}_{p}^{H})}}.
\end{equation}
Since $\mathbf{P}_{p}$ depends on $\lambda$ and vice versa, an alternating optimization procedure is employed to update $\lambda$ and obtain $\mathbf{P}_{p}$. Other robust strategies could be considered \cite{locsme,okspme,lrcc,rapa,rrsprec,rra} as well as linear and non linear precoders \cite{gbd,wlbd,rsbd,mbthp,rmbthp,rsthp}.

%%%%%%%%%%%%%%%%%%%%%%%%%%%%%%%%%%%%%%%%%%%%%%%%%%%%%%%%%%%%%%%%%%%%%%%%%%%%%%%%%%%%%%%%%%%%%%%%%%%%%%%%%%%%%%%%%%%%%%%%%%%%%%%%%%%%%%%%%%%%%%%%%%%%%%

\section{Sum-Rate Analysis}
Assuming Gaussian signaling, the instantaneous common rate (CR) achieved by the proposed scheme at the $k$-th user belonging to $\mathcal{K}i$ is expressed as $R_{c_i,k}=\log_2\left(1+\gamma_{c_i,k}\right)$, where $\gamma_{c_i,k}$ is the signal-to-interference-plus-noise ratio (SINR) when decoding the $i$-th common string. In a similar manner, the instantaneous private rate (PR) for user $k$ is given by $R_k=\log_2\left(1+\gamma_k\right)$, where $\gamma_k$ is the SINR when decoding the $k$th private stream. Accordingly, the instantaneous sum-rate can be written as
\begin{equation}
S_i=\sum_{j=1}^{C}\min_{k\in\mathcal{K}j}R_{c_j,k}+\sum_{l=1}^{K} R_{l}.
\label{instantaneous sum-rate}
\end{equation}
It is important to emphasize that the minimum CR across users within each cluster is considered in \eqref{instantaneous sum-rate} to ensure successful decoding of the common message by all users.

However, when imperfect CSIT is taken into account, the instantaneous rates are generally not achievable. To overcome this limitation, we adopt the average sum-rate (ASR), which captures the impact of channel estimation errors through statistical averaging. The ASR is composed of the average CR and the average PR. Specifically, the average CR for user $k$ is defined as the conditional expectation of the instantaneous CR given the channel estimate, i.e.,
$\bar{R}{c_j,k}=\mathbb{E}\left[R{c_j,k}\left(\mathbf{G}\right)\mid\mathbf{\hat{G}}\right]$.
Similarly, the average PR for user $k$ is given by
$\bar{R}{k}=\mathbb{E}\left[R{k}\left(\mathbf{G}\right)\mid\mathbf{\hat{G}}\right]$.
Thus, the ASR is obtained as
\begin{equation}
S_a=\sum_{j=1}^{N_c}\min_{k\in\mathcal{K}j}\bar{R}{c_j,k}+\sum_{l=1}^{K}\bar{R}_l.
\label{system average sum rate}
\end{equation}

To evaluate the long-term system performance over multiple channel realizations, we consider the ergodic sum-rate (ESR). Analogous to the ASR, the ESR consists of the ergodic common rate (ECR) and the ergodic private rate (EPR). The ECR is defined as the expectation of the average CR over channel realizations, i.e.,
$R_{e,c}=\sum_{j=1}^{N_c}\min_{k\in\mathcal{K}j}\mathbb{E}\left[\bar{R}{c_j,k}\right]$,
while the EPR is given by
$R_{e,p}=\sum_{l=1}^K \mathbb{E}\left[\bar{R}l\right]$.
Consequently, the ESR of the proposed RS-CF system is expressed as
\begin{equation}
S_e=\sum_{j=1}^{N_c}\min_{k\in \mathcal{K}j}\mathbb{E}\left[\bar{R}{c_j,k}\right]+\sum_{l=1}^K \mathbb{E}\left[\bar{R}_l\right].
\label{system ergodic sum rate}
\end{equation}

\section{Power Allocation}
\label{sec:alloc}

The performance of the proposed RS-CF architecture strongly depends on proper power allocation to the common streams. The achieved sum-rate, adopted here as the main performance metric, is directly influenced by how power is distributed. Unlike conventional approaches, the proposed RS-CF scheme transmits one common message per cluster, which increases the complexity of the power allocation task since multiple common streams must be considered.

A portion of the available power is reserved for common symbols such that $\lVert \mathbf{p}_{c,i}\rVert^2=\delta_i P_t$, where $\delta_i\in[0,1]$ represents the power fraction assigned to the $i$-th common stream and
$\sum_{i=1}^{C}\delta_i<1$.
The remaining power, $\left(1-\sum_{i=1}^{C}\delta_i\right)P_t$, is allocated to private streams.

Thus, power allocation reduces to determining the vector $\boldsymbol{\delta}=
[\delta_1,\delta_2,\ldots,\delta_{N_c}]^{\mathrm T}$, which defines the common-stream power fractions. When properly selected, RS-CF performance is guaranteed to be at least as good as conventional CF since setting $\boldsymbol{\delta}=\mathbf{0}$ recovers the standard CF scheme. Let $\boldsymbol{\delta}_i^{(o)}$ denote the optimal allocation for the $i$-th channel realization. The goal is to find the sequence $\boldsymbol{\Delta}^{(o)} =
[\boldsymbol{\delta}_1^{(o)},\ldots,\boldsymbol{\delta}_L^{(o)}]$ that maximizes ESR:
\begin{equation}
\boldsymbol{\Delta}^{(o)}=\max_{\boldsymbol{\Delta}} S_e(\boldsymbol{\Delta}).
\end{equation}
Since this problem is non-convex and channel-dependent, it is relaxed into independent optimizations per channel realization, maximizing the average sum-rate (ASR) as follows:
\begin{equation}
\boldsymbol{\delta}_i^{(o)}=\max_{\boldsymbol{\delta}_i} S_a(\boldsymbol{\delta}_i).
\end{equation}
Although ESR optimization may yield higher performance, ASR-based optimization improves tractability by decoupling realizations. A direct exhaustive search can determine suitable values of $\boldsymbol{\delta}_i^{(o)}$, however, its complexity increases rapidly with the number of clusters. To simplify the procedure, equal power allocation among common streams is enforced, i.e., $
\lVert\mathbf{p}_{c,i}\rVert^2=\lVert \mathbf{p}_{c,j}\rVert^2,\quad \forall i,j. $
This reduces the problem to finding a single parameter $\delta=N_c\delta_i$ that maximizes
\begin{align}
\underset{\delta}{\textrm{maximize}} \quad &
\left(
\sum_{j=1}^{N_c}\min_k \bar{R}_{c_j,k}(\delta)
+\sum_{k=1}^{K}\bar{R}_k(\delta)
\right) \nonumber\\
\text{subject to} \quad &
\mathbb{E}\!\left[\lVert\mathbf{x}^{(\mathrm{RS})}\rVert^2\right]\le P_t.
\end{align}

Starting from $\delta=0$ (equivalent to conventional CF), the ASR is computed. The value of $\delta$ is then increased by a step size $\mu$, and the available common power
$\delta P_t$
is equally distributed across clusters. If the ASR improves, the value of $\delta$  is stored in $\delta^{(o)}$ and the process continues until $\delta=1$. Another effective strategy for distributing power between the common and private streams is to evaluate the sum-rate at the saturation point of the conventional precoder without RS. The power allocated to the private streams is selected such that the private sum-rate matches the performance of the conventional scheme, while the remaining power is assigned to $\delta$. Alternative methods such as convex optimization and monotonic optimization may also be applied.

\section{Simulation Results}

We evaluate the performance of the proposed precoder for RS-CF by means of numerical simulations. In all simulations, the term "CB" in the legends indicates a cluster-based RS-CF system. Morevover, CB-MMSE-OCLm denotes the proposed precoding scheme with OCL interference mitigation. 

In all simulations, we consider a setup with twelve APs, six users, and imperfect CSIT, where the channel estimation error variance is set to $0.015$. Users are separated into three disjoint clusters. The power allocation procedure is carried out over a grid with step size $0.05$. To evaluate the ASR, we use $100$ realizations of the channel estimation error matrix $\tilde{\mathbf{G}}$. Moreover, the ESR is obtained from $100$ independent channel realizations, which results in a total of $10\,000$ trials. The large-scale fading coefficients are modeled by
\begin{equation}
\zeta_{m,k}=P_{m,k}\cdot 10^{\frac{\sigma^{(\mathrm{s})} z_{m,k}}{10}},
\end{equation}
where $P_{m,k}$ denotes the path-loss component. The shadowing term is modeled as a log-normal random variable,
$10^{\frac{\sigma^{(\mathrm{s})} z_{m,k}}{10}}$,
where $\sigma^{(\mathrm{s})}=8$ dB is the standard deviation and $z_{m,k}$ is a Gaussian random variable with zero mean and unit variance. The path loss in dB is described by the following three-slope model:
\begin{align}
P_{m,k}=
\begin{cases}
-L-35\log_{10}(d_{m,k}), & d_{m,k}>d_1,\\
-L-15\log_{10}(d_1)-20\log_{10}(d_{m,k}), & d_0< d_{m,k}\leq d_1,\\
-L-15\log_{10}(d_1)-20\log_{10}(d_0), & \text{otherwise},
\end{cases}
\end{align}
where $d_{m,k}$ denotes the distance between the $m$-th AP and the $k$-th user, with $d_1=50$ m and $d_0=10$ m. The attenuation constant $L$ is given by
\begin{align}
L ={}& 46.3 + 33.9\log_{10}(f) - 13.82\log_{10}(h_{\mathrm{AP}}) \nonumber\\
&-\left(1.1\log_{10}(f)-0.7\right)h_u
+\left(1.56\log_{10}(f)-0.8\right),
\end{align}
where $h_{\mathrm{AP}}=15$ m and $h_u=1.65$ m denote the heights of the AP and the user equipment above the ground, respectively, and the carrier frequency is set to $f=1900$ MHz.

The noise variance is defined as $\sigma_w^2=T_0 k_B B N_f$, where $T_0=290$ K is the noise temperature, $k_B=1.381\times 10^{-23}$ J/K is Boltzmann's constant, $B=20$ MHz is the system bandwidth, and $N_f=9$ dB is the noise figure. Finally, the signal-to-noise ratio (SNR) is defined as
\begin{equation}
\mathrm{SNR}=\frac{P_t\,\mathrm{Tr}\!\left(\mathbf{G}^{\mathrm{T}}\mathbf{G}^{*}\right)}{M K \sigma_w^2}.
\end{equation}

\begin{figure}[ht]
    \begin{center} \includegraphics[width=0.85\linewidth]{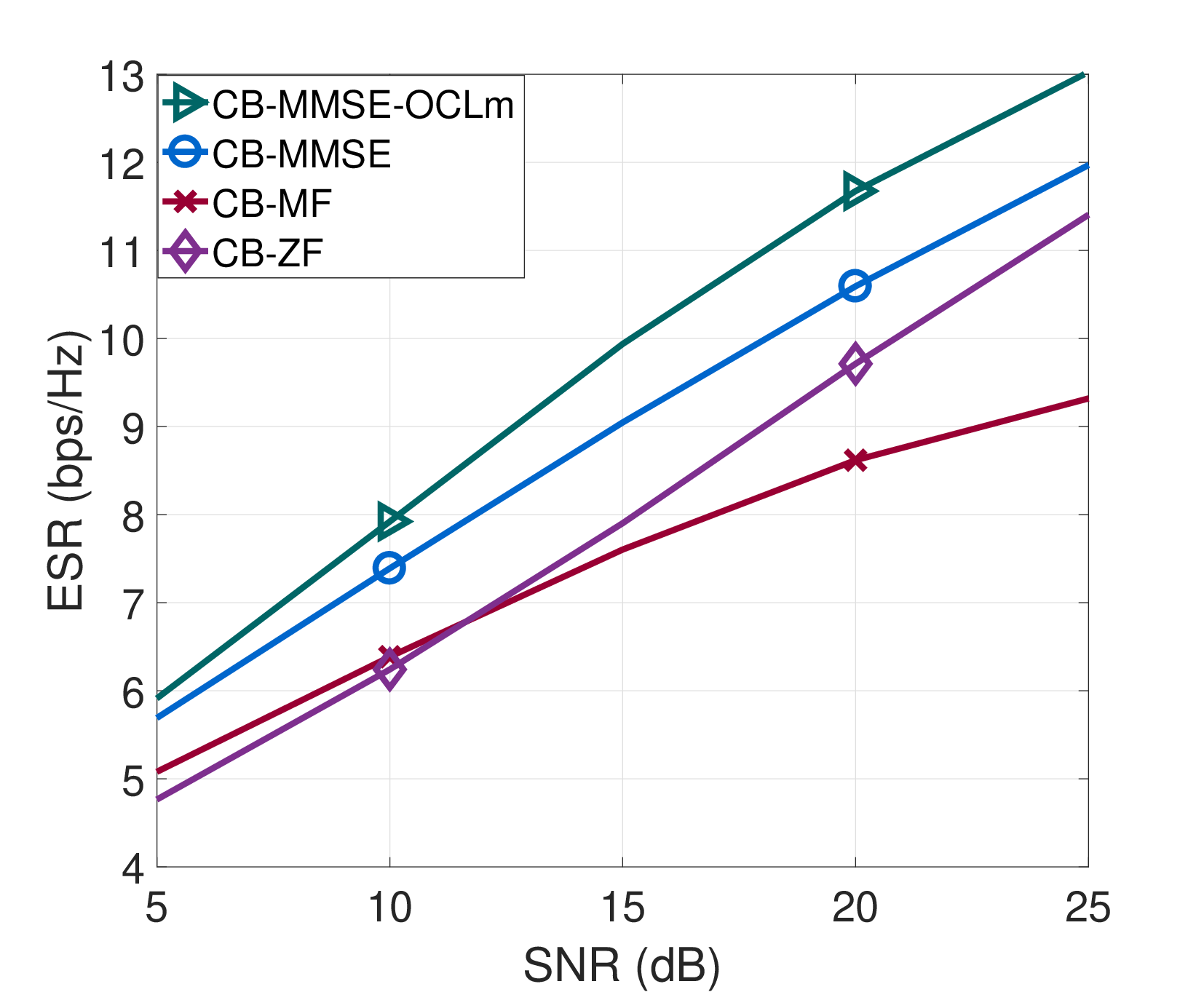}
        \vspace{-1.05em}
    \caption{ESR performance of the precoders with OCL interference mitigation}
    \label{Fig2}
    \end{center}
\end{figure}

In the first experiment, we compare the ESR of the proposed precoder with OCL interference mitigation, against conventional precoders for CB-RS-CF systems employing an SVD common precoder without OCL interference mitigation. As shown in Fig.~\ref{Fig2}, the proposed technique outperforms the conventional approaches, thereby demonstrating the impact of OCL interference mitigation. This behavior is expected since the proposed scheme enhances the performance of both the common and private streams by mitigating OCL interference.

\begin{figure}[ht]
    \begin{center} \includegraphics[width=0.85\linewidth]{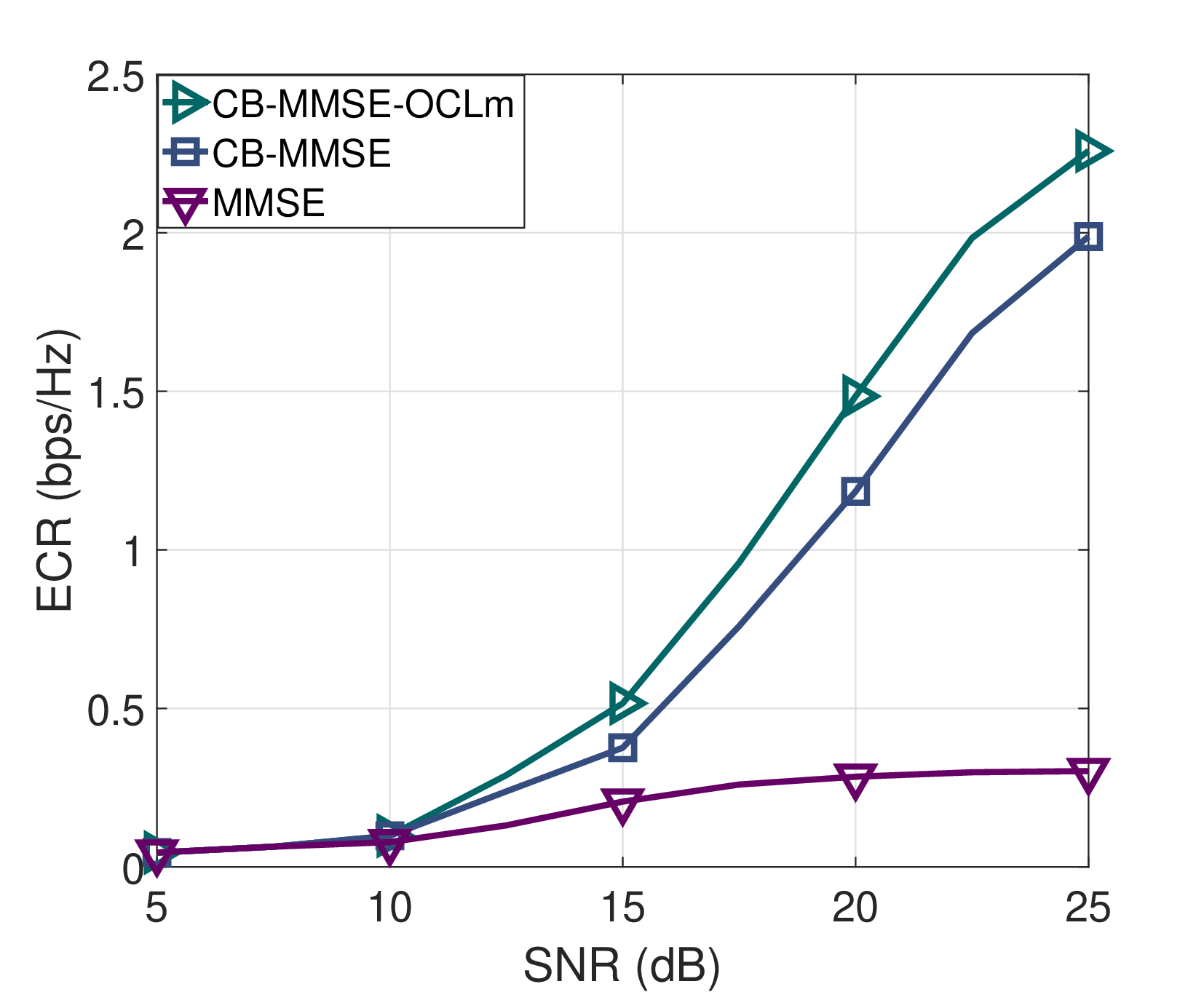}
        \vspace{-1.05em}
    \caption{ECR performance of the precoders with OCL interference mitigation}
    \label{Fig3}
    \end{center}
\end{figure}

In the second example, we assess the ergodic common rate (ECR) performance of the proposed technique and compare it with conventional RS-CF linear approaches. In particular, "RS-CF-MMSE" denotes the conventional MMSE precoder without clustering. The best performance is achieved by CB-MMSE-OCLm due to OCL interference mitigation, as depicted in Fig.~\ref{Fig3}. In contrast, the worst performance is obtained by the conventional RS-CF-MMSE without clustering, since the common rate is limited by the performance of the worst user in the entire network.

\section{Conclusions}

This paper proposed a cluster-based RS-CF precoding framework with OCL interference mitigation. The proposed RS-CF-MMSE-OCLm precoder incorporates statistical knowledge of the OCL interference into the precoder design, enhancing the overall performance of the system. Numerical results demonstrated the effectiveness of the proposed approach in terms of ESR and ECR by consistently outperforming conventional linear precoders without OCL interference mitigation.

\bibliographystyle{IEEEtran}
\bibliography{CellFree}

\end{document}